\documentclass[11pt]{article}

\usepackage[final]{acl}

\usepackage{times}
\usepackage{latexsym}
\usepackage{booktabs}
\usepackage{amsmath}

\newcommand{\rv}[1]{\textsc{RailVaani}}
\newcommand{\rk}[1]{\textbf{RailKosh}}
\newcommand{\wl}[1]{\texttt{whisper-large-v3}}

\usepackage[T1]{fontenc}

\usepackage[utf8]{inputenc}

\usepackage{microtype}

\usepackage{inconsolata}

\usepackage{graphicx}

\usepackage[utf8]{inputenc}
\usepackage[T1]{fontenc}
\usepackage{fontenc}

\title{\rv{}: An Optimized Bilingual ASR Pipeline for\\ Entity-Rich Railway Announcements}

\author{
  Anand Kumar Rai \\
  IIT Kharagpur \\
  \And
  Swar Desai \\
  IIT Kharagpur \\
   \And
  Shshank Mittal \\
  IIT Kharagpur \\
  \And
  Animesh Mukherjee \\
  IIT Kharagpur \\
}

\begin{document}
\makeatletter
\acl@anonymizefalse
\makeatother
\maketitle
\begin{abstract}

Automatic Speech Recognition (ASR) for railway announcements is challenging due to noisy environments and dense, entity-rich content. We introduce \rv{}, a low-latency bilingual (Hindi-English) ASR pipeline for Indian railway public address (PA) announcements, benchmarked on \rk{} --- the first bilingual annotated corpus of real railway PA audio (1,513 clips: 1,000 English, 513 Hindi; 53 stations; gold transcripts and entity labels). We evaluate ASR baselines and their LoRA fine-tuned variants with 
database-aware (DB-aware) post-processing (PP), using WER and 
\textit{task score} (mean of train number accuracy, platform accuracy, and announcement-type macro-F1), as task score is the more passenger-relevant metric for this domain. Our key findings: (\textit{i})~on English PA, our deployed system (Whisper Small + LoRA + PP) achieves 69.8\% task score at a real-time factor (RTF) of 0.75; a larger variant (Qwen3-ASR-0.6B + LoRA + PP) matches Google STT (79.7\% vs.\ 79.3\%) at RTF=1.37; (\textit{ii})~on Hindi PA, our deployed system (collabora/whisper-small-hindi + LoRA + PP) achieves 60.7\% task score at RTF=0.83, surpassing \wl{} (43.5\%) with a 6$\times$ smaller model; and (\textit{iii})~a user study ($N$=63, SUS-style median=90.0) indicates strong perceived usability. Both deployed systems run faster than real-time on CPU, enabling deployment without GPU infrastructure. \rv{}, \rk{}, and the RailKosh annotation toolkit are fully 
open-source.

\end{abstract}
\section{Introduction}

Railway public address (PA) announcements serve as the primary 
real-time communication channel at Indian railway stations, conveying 
critical information --- train arrivals, departures, platform 
assignments, delays, and cancellations --- to millions of passengers 
daily. Yet passengers frequently miss or misinterpret these announcements. 
PA systems introduce reverb, frequency distortion, and background noise that significantly degrade speech intelligibility 
, posing particular challenges for elderly passengers, hearing-impaired travellers, non-native speakers, and first-time users \cite{gregori2023automatic,kumar2020railway,sapkota2020accessible}.


Indian Railways serves over 23 million passengers daily across 
approximately 7,000 stations \cite{kumar2020railway}. Public 
announcements are delivered through the Integrated Passenger 
Information System (IPIS) \cite{rdso2021ipis}, automatically 
generating announcements by concatenating pre-recorded audio 
segments at runtime and playing them through the station PA speakers. Automating the understanding of these announcements can significantly benefit hearing-impaired travellers, the elderly 
passengers, and non-native speakers who struggle to parse them 
in noisy environments \cite{gregori2023automatic,strik1997spoken}.

However, current standard benchmarks such as Whisper and QwenASR \cite{radford2023robust,shi2026qwen3} struggle to transcribe railway PA audio reliably. The stitched nature of IPIS audio introduces prosodic discontinuities at splice points between concatenated segments, while low-fidelity PA speakers in crowded environments further degrade intelligibility. Announcements are also entity-rich; a single 20-second clip contains a train number, train name, origin, destination, via stations, platform number, and delay status --- yet embedded in formulaic filler phrases (\textit{``May I have your 
attention please\ldots''}) irrelevant to passenger action, causing standard WER to overstate system failure on practically important content. While domain adaptation \cite{hsu2017unsupervised,sim2024comparison}, LoRA fine-tuning \cite{hu2022lora}, and post-processing against domain knowledge bases \cite{tang2024improving} have shown promise in 
specialised ASR settings, they remain unexplored for Indian railway PA audio, where entity vocabularies span thousands of station names, train numbers, and regional language variants.\\
We introduce \rv{}\footnote{\url{https://huggingface.co/spaces/raianand/RailVani}}, a bilingual (Hindi-English) 
end-to-end PA understanding pipeline comprising three components: 
(\textit{i})~domain-adapted ASR modules\footnote{\url{https://huggingface.co/raianand/collabora-whisper-railvaani-ft}}\footnote{\url{https://huggingface.co/raianand/railvaani-whisper-small-ft}} for Hindi and English PA announcements running on CPU via 
\texttt{faster-whisper} for low-latency real-time inference; 
(\textit{ii})~a DB-aware entity extraction module supporting 
train number, platform, and route extraction in both Devanagari 
and Roman scripts with edit-distance correction against a curated 
train number database\footnote{\url{https://huggingface.co/datasets/raianand/RailVaani-StationTrainDict}}; and (\textit{iii})~a MuRIL-based 
\cite{khanuja2021muril} announcement type classifier\footnote{\url{https://huggingface.co/raianand/railvaani-muril-classifier}} covering 
arrival, departure, standing, delay, and other categories. 
To support systematic evaluation, we introduce \rk{}\footnote{\url{https://huggingface.co/datasets/raianand/RailKosh}}, 
the first bilingual annotated corpus of real Indian railway PA 
audio (1,513 clips, 53 stations, gold transcripts and entity 
labels), and the \textbf{RailKosh Annotation Toolkit}\footnote{\url{https://github.com/raianand1991/railkosh-toolkit}}, a 
zero-install tool with silver transcript pre-filling, multilingual 
input support, and automatic inter-annotator agreement computation.\\
We evaluate various ASR systems on \rk{} using WER and 
\textit{task score} (mean of train number accuracy, platform accuracy, 
and announcement-type macro-F1) on English ($n$=1,000) and Hindi 
($n$=513) test sets. \rv{} surpasses \wl{} on both languages, achieving 
79.7\% task score on English (2.5$\times$ smaller model) and 60.7\% on 
Hindi (6$\times$ smaller model), matching Google STT on English task 
score while running entirely on CPU. A user study ($N$=63, SUS-style 
score median = 90.0) confirms practical utility. \rk{} and the 
train/station database are released under CC-BY-4.0, while \rv{}, its 
ASR models, the announcement classifier, and the Annotation Toolkit 
are released under MIT licence.

\begin{table}[t]
\centering
\small
\begin{tabular}{lrr}
\toprule
\textbf{Statistic} & \textbf{English} & \textbf{Hindi} \\
\midrule
Total clips & 1,000 & 513 \\
Total duration & 4.4h & 3.1h \\

Unique trains & 385 & 304 \\
Unique stations & 414 & 238 \\
Avg clip duration & 15.8s & 21.8s \\
Median SNR(dB) & $-$0.6 & 0.4 \\
\midrule
\multicolumn{3}{l}{\textit{Announcement type}} \\
Arrival & 594 (59.4\%) & 206 (40.2\%) \\
Departure & 205 (20.5\%) & 96 (18.7\%) \\
Standing & 98 (9.8\%) & 116 (22.6\%) \\
Delay & 92 (9.2\%) & 39 (7.6\%) \\
Other & 11 (1.1\%) & 56 (10.9\%) \\

\bottomrule
\end{tabular}
\caption{\rk{} corpus statistics. Hindi clips are longer on
average (21.8s vs 15.8s) due to more complex announcement 
structures. Other includes `Cancelled', `Rescheduled', and `Platform 
Change'. Unique stations count all `From', `To', and `Via' stations 
across the corpus.}
\label{tab:corpus}
\end{table}

\section{Dataset}
\label{sec:corpus}

\subsection{\rk{} data collection}

\rk{} comprises 1,513 real PA audio clips (4.4 hours English, 
3.1 hours Hindi) recorded across 53 Indian railway stations (list is provided in Annexure). 
Audio was collected from two sources: direct station recordings 
by the authors spanning major junction stations like New Delhi, Chandigarh, Howrah, and publicly available railway videos from 
YouTube channels\footnote{\url{https://www.youtube.com/@RailGuruji}; 
\url{https://www.youtube.com/@GopiRailworld}.}. This combination 
captures natural variation in PA audio quality, PA system 
characteristics, and announcement styles across the Indian 
Railways network.

The detailed statistics are presented in Table~\ref{tab:corpus}. 
\rk{} clips exhibit near-zero SNR across both languages 
(English: $-$0.6~dB, Hindi: 0.4~dB median), reflecting the 
challenging acoustic conditions of real PA environments where 
background noise is comparable in power to the speech signal. 
For ASR evaluation, \rk{} is used strictly as a benchmark set: no
\rk{} audio-transcript pair is used to fine-tune the ASR models.

\subsection{Annotation process and toolkit}

All clips were manually transcribed and annotated using the \textbf{RailKosh Annotation Toolkit}, released as an open-source contribution. Google Speech-to-Text (STT)\footnote{\url{https://cloud.google.com/speech-to-text}} outputs served as silver transcripts, pre-filling the interface to accelerate manual correction. Annotators corrected ASR errors and verified five structured entity fields per clip: train number, train name, announcement type, platform number, and route (origin, via, destination). Structured fields achieved 100\% agreement, as PA announcements follow a fixed template structure that leaves no ambiguity in entity values. Transcript-level agreement was strong (Cohen's $\kappa = 0.73$), with disagreements resolved through adjudication before finalising the gold transcripts. The toolkit is detailed in Appendix \ref{app:toolkit}.

\subsection{Synthetic data generation}
\label{sec:finetuning}

To address the scarcity of labelled railway PA audio for 
fine-tuning, we construct a template-driven synthetic data 
pipeline. Announcement templates covering five types (`Arrival', `Departure',
`Standing', `Delay', `Other') include placeholders 
for train number, train name, origin, destination, via 
stations, platform number, and delay duration, populated 
using Indian Railways metadata from IndiaRailInfo\footnote{\url{https://indiarailinfo.com/}} 
and a Kaggle railway dataset.\footnote{\url{https://www.kaggle.com/datasets/sripaadsrinivasan/indian-railways-dataset}} 
Numerical fields (train and platform numbers) are assembled 
from concatenated human-recorded digit clips to improve 
naturalness, mirroring the stitched structure of real IPIS 
announcements \cite{rdso2021ipis}.

Audio is synthesised using two TTS engines: Google TTS 
(gTTS)\footnote{\url{https://pypi.org/project/gTTS/}} and 
Microsoft Azure Neural TTS,\footnote{\url{https://azure.microsoft.com/en-us/products/ai-services/ai-speech/}} 
producing 5,088 clips from each engine for a total of 10,176 
clips per language ($\approx$41 hours English, $\approx$52 
hours Hindi). 

\section{System architecture}
\label{sec:system}

\begin{figure*}[h]
    \centering
    \includegraphics[width=0.9\textwidth]{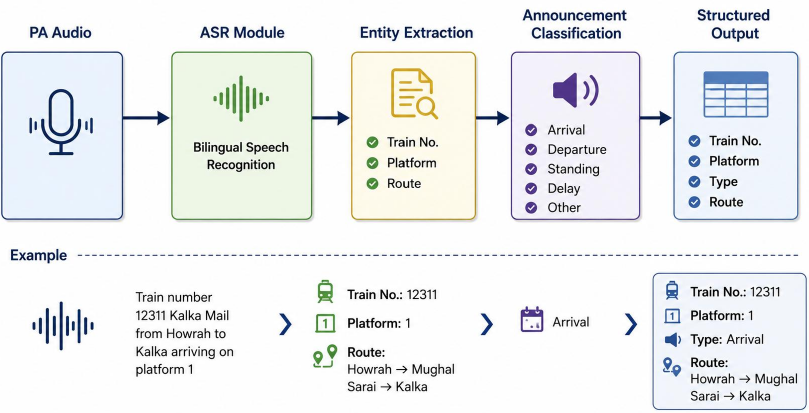}
    \caption{\rv{} system architecture. PA audio is processed 
through three sequential stages: ASR, entity extraction, and 
announcement classification --- producing structured 
passenger-actionable output.}
    \label{fig:pipeline}
\end{figure*}

\rv{} processes raw PA audio through a \textsc{LoRA} fine-tuned ASR module, followed by DB-aware post-processing(PP) of the generated transcript via an entity extraction module and an announcement type classifier (Figure~\ref{fig:pipeline}). The system operates bilingually, unifying Hindi (Devanagari) and English (Roman) under a common output schema.

\subsection{ASR module}
\label{sec:asr}

The ASR module uses \texttt{faster-whisper} for low-latency CPU inference. For English, the deployed system uses \texttt{Whisper-Small} fine-tuned with \textsc{LoRA} (69.8\% Task Score); \texttt{Qwen3-ASR-0.6B} with \textsc{LoRA} achieves the best English result (79.7\% Task Score) but requires GPU and is available as an optional model selection in the demo. We also evaluate \texttt{whisper-small} and other open-source baselines. For Hindi,
the deployed system uses a \textsc{LoRA} fine-tuned variant of
\texttt{collabora/whisper-small-hindi}. The synthetic dataset used for LoRA fine-tune ASR models for both languages is described in Section~\ref{sec:finetuning}.

All fine-tuning uses \textsc{LoRA} \cite{hu2022lora} ($r$=32, $\alpha$=64) applied to all attention and feed-forward projection matrices. For English, we fine-tune \texttt{whisper-small} and \texttt{qwen3-asr-0.6}B; for Hindi, we fine-tune \texttt{collabora/whisper-small-hindi}. All models are trained on their respective 10,176 synthetic clips for 10 epochs with 
a learning rate of $10^{-4}$ and batch size of 8.

\subsection{Entity extraction}
\label{sec:extraction}
Entities are extracted from the ASR transcript using language-specific 
rule-based methods. Train numbers are recovered via a multi-stage 
cascade (digit detection, word-to-digit mapping, edit-distance 
correction against the curated train database\footnote{\url{https://huggingface.co/datasets/raianand/RailVaani-StationTrainDict}}). 
Platform numbers use script-specific regex with digit-word fallback, 
validated against known platforms per station. The train name and route are retrieved from the database once the train number is validated. 

\subsection{Announcement type classifier}
\label{sec:classifier}

Keyword rules achieve only 15.9\% macro F1 on noisy ASR output, so we
fine-tune \texttt{google/muril-base-cased}\cite{khanuja2021muril}\footnote{https://huggingface.co/google/muril-base-cased} for
five-way announcement classification: `Arrival', `Departure', `Standing', `Delay',
and `Other'. Separate English and Hindi classifiers are evaluated using
5-fold cross-validation on \rk{}; all reported AnnType F1 and task
score values use out-of-fold predictions.

\section{Experiments}
\label{sec:experiments}

\subsection{Baseline systems}
\label{sec:baselines}

For English PA evaluation, we benchmark open-source baselines including \wl{}, \texttt{whisper-small} \cite{radford2023robust}, \texttt{qwen3-asr-1.7B} and \texttt{qwen3-asr-0.6B} 
\cite{shi2026qwen3}, and \texttt{conformer-large} \cite{gulati2020conformer}, covering Seq2Seq, LLM-based, and CTC architectures across a parameter range of 120M--1.7B. 

For Hindi PA evaluation, we benchmark open-source baseline systems: \wl{}, \texttt{qwen3-asr-1.7B}, and \texttt{whisper-small}, alongside two Hindi fine-tuned Whisper variants: 
\texttt{collabora/whisper-small-hindi}\footnote{\url{https://huggingface.co/collabora/whisper-small-hindi}} (\texttt{whisper-small} fine-tuned on 3,000 hours of Hindi speech) and 
\textsc{ARTPARK} \texttt{whisper-large-v3-vaani-hindi}\footnote{\url{https://huggingface.co/ARTPARK-IISc/whisper-large-v3-vaani-hindi}} (\wl{} fine-tuned on 718 hours of Hindi speech from project Vaani \cite{pulikodan2026vaanicapturinglanguagelandscape}, covering 773 Indian districts).

Google Speech-to-Text Chirp2\footnote{https://cloud.google.com/speech-to-text} serves as the commercial API reference across both English and Hindi evaluations.




\subsection{Task score: A domain-appropriate metric}
\label{sec:taskscore}

Standard WER is inflated on PA audio by filler phrases 
and Roman-script station names in predictions mismatching 
Devanagari gold references. We define 

\noindent $\text{Task score} = \frac{1}{3}(\text{TN\_Acc} + 
\text{Plat\_Acc} + \text{Type\_F1})$

\noindent where TN\_Acc is exact-match train number accuracy, 
Plat\_Acc is exact-match platform accuracy, and 
Type\_F1 is macro-averaged F1 over five announcement
types. Task score directly measures whether a passenger 
can board the correct train on the correct platform.

\subsection{Results}
\label{sec:results}

\noindent\textbf{English PA (Table~\ref{tab:english}).}
The \texttt{qwen3-asr-0.6B} + \textsc{LoRA} + PP setup achieves 79.7\% task score, surpassing Google STT (79.3\%) without cloud API calls, enabling privacy-preserving, offline-capable deployment at stations with intermittent connectivity. \texttt{LoRA} fine-tuning yields the largest WER reduction across all systems (\texttt{whisper-small}: $-$12.9pp, \texttt{qwen3-asr-0.6B}: $-$2.7pp), while DB-aware PP adds a consistent +5.4-point task score gain across all architectures~\ref{tab:pp_impact}. For latency-constrained deployment, \texttt{whisper-small} + \textsc{LoRA} + PP offers the best speed-accuracy tradeoff (RTF\footnote{\url{https://openvoice-tech.net/index.php/Real-time-factor}}=0.75, 69.8\% task score).

\noindent\textbf{Hindi PA (Table~\ref{tab:hindi}).}
\textsc{LoRA} fine-tuned \texttt{collabora/whisper-small-hindi} with DB-aware PP achieves 60.7\% task score at RTF=0.83---the best open-source result---outperforming \wl{}   (43.5\%) with 6$\times$ fewer parameters. \texttt{qwen3-asr-1.7B} collapses to 11.2\% task score and is also the slowest system tested (RTF=5.28), suggesting LLM-based ASR is poorly suited to Hindi PA acoustics in both accuracy and latency. 
Google STT (Task Score: 66.7\%) remains the ceiling, a 6-point gap to the best open-source system.

\begin{table}[t]
\centering
\scriptsize
\setlength{\tabcolsep}{1.5pt}
\begin{tabular}{lrrrrrr}
\toprule
\textbf{System} & 
\textbf{WER}$\downarrow$ & \textbf{TN}$\uparrow$ & 
\textbf{Plat}$\uparrow$ & \textbf{AnnF1}$\uparrow$ & \textbf{Task}$\uparrow$ & \textbf{Lat.(s)}$\downarrow$ \\
\midrule
\multicolumn{6}{l}{\textit{--- Commercial API ---}} \\
Google STT Chirp2 & 45.0 & 78.5 & 83.0 & 76.3 & 79.3 & NA\\
\midrule
\multicolumn{6}{l}{\textit{--- Open-source baselines ---}} \\
\wl{}  & 35.0 & 63.3 & 70.6 & 75.3 & 69.7 & 56.2 \\
\texttt{qwen3-asr-1.7B}    & 28.9 & 79.0 & 83.6 & 78.7 & 80.4 & 45.4 \\
\texttt{whisper-small}     & 52.1 & 40.3 & 64.4 & 65.1 & 56.6 & 11.5\\
\texttt{conformer-large}   & 58.1 & 48.6 & 56.0 & 64.7 & 56.4 &3.4\\
\texttt{qwen3-asr-0.6B}   & 35.9 & 69.9 & 84.6 & 75.5 & 76.7  &21.3\\
\midrule

\multicolumn{6}{l}{\textit{--- LoRA fine-tuned + DB-aware post-processing(PP) ---}} \\
\texttt{whisper-small}        & 39.2 & 66.4 & 74.0 & 69.1 & 69.8 & 11.8 \\
\texttt{conformer-large}   & 55.7 & 49.6 & 49.8 & 62.9 & 54.1 & 3.7 \\
\texttt{qwen3-asr-0.6B} & 33.2 & 76.3 & 82.4 & 80.5 & \textbf{79.7} & 21.6 \\
\bottomrule
\end{tabular}
\caption{English PA results on \rk{} ($n$=1,000). Whisper variants have used \texttt{faster-whisper} implementation. \textbf{Lat(s)} is average inference time on CPU.}
\label{tab:english}
\end{table}

\begin{table}[t]
\centering
\scriptsize
\setlength{\tabcolsep}{1.5pt}
\begin{tabular}{lrrrrrr}
\toprule
\textbf{System} & 
\textbf{WER}$\downarrow$ & \textbf{TN}$\uparrow$ & 
\textbf{Plat}$\uparrow$ & \textbf{AnnF1}$\uparrow$ & \textbf{Task}$\uparrow$ & \textbf{Lat.(s)}$\downarrow$  \\
\midrule
\multicolumn{6}{l}{\textit{--- Commercial API ---}} \\
Google STT Chirp2       & 15.3 & 80.9 & 60.9 & 58.3 & 66.7&NA \\
\midrule
\multicolumn{6}{l}{\textit{--- Open-source baselines ---}} \\
\wl{}      & 73.1 & 51.5 &  8.0 & 71.0 & 43.5 & 76.5 \\
\texttt{qwen3-asr-1.7B}          & 97.1 &  2.8 &  3.0 & 27.9 & 11.2& 115.2\\
\texttt{whisper-small}           & 94.6 & 2.5 & 0 & 34 & 12.2 & 17.9\\
\texttt{collabora}    & 61.2 & 57.4 & 10.9 & 77.6 & 48.6 & 17.9\\
ARTPARK LV3 Vaani       & 67.5 & 51.9 & 11.4 & 64.8 & 42.7 & 76.5\\
\midrule

\multicolumn{6}{l}{\textit{--- LoRA fine-tuned + DB-aware post-processing(PP) ---}} \\
\texttt{whisper-small}   & 93.8 & 26.5 & 11.9 & 47.3 & 28.5 & 18.2 \\
\texttt{collabora}      & 65.9 & 65 & 46.2 & 70.9 & \textbf{60.7} & 18.2\\
\midrule
\multicolumn{6}{l}{\textit{--- Ablation of LoRA variants on collabora  ---}} \\
\texttt{collabora} + \textsuperscript{}{VanillaAug}   & 81.9 & 60.0 & 56.7 & 63.9 & 60.2 & 18.2\\
\texttt{collabora} + \textsc{InfoNCE}       & 74.2 & 61.4 & 43.8 & 55.5 & 53.6 & 18.2\\
\bottomrule
\end{tabular}
\caption{Hindi PA results on \rk{} ($n$=513).
}
\label{tab:hindi}
\end{table}

\begin{table}[t]
\centering
\scriptsize
\setlength{\tabcolsep}{3pt}
\begin{tabular}{lrr}
\toprule
\textbf{Ann. Type} &
\textbf{English} & 
\textbf{Hindi} \\
\midrule
Arrival   & 86.5 & 77.4 \\
Departure & 75.8 & 82.1 \\
Standing  & 59.3 & 68.5 \\
Delay     & 79 & 73.5 \\
Other     & 95.2 & 51.1 \\

\bottomrule
\end{tabular}
\caption{Per-type announcement type F1 (\%) for  English 
(\texttt{qwen3-asr-0.6B} + \textsc{LoRA} + PP) and Hindi 
(\texttt{collabora/whisper-small-hindi} + \textsc{LoRA} + PP) systems.}
\label{tab:pertype}
\end{table}

\begin{table}[t]
\centering
\scriptsize
\setlength{\tabcolsep}{3pt}
\begin{tabular}{lrrrr}
\toprule
\textbf{System} &
\textbf{$\Delta$TN} & 
\textbf{$\Delta$Plat} &
\textbf{$\Delta$AnnF1} &
\textbf{$\Delta$Task} \\
\midrule
\texttt{whisper-small} + \textsc{LoRA}  & +4.6 & +3.6 & +10.4 & +6.2 \\
\texttt{conformer-large} + \textsc{LoRA} & +1.0 & +1.1 & +8.4  & +3.7 \\
\texttt{qwen3-asr-0.6B} + \textsc{LoRA} & +4.7 & +6.6 & +7.3  & +6.2 \\
\midrule
Avg gain & +3.4 & +3.8 & +8.7 & +5.4 \\
\bottomrule
\end{tabular}
\caption{Impact of DB-aware post-processing on \textsc{LoRA} fine-tuned 
systems (English, $n$=1,000). 
}
\label{tab:pp_impact}
\end{table}

\subsection{Hindi fine-tuning ablation}
\label{sec:ablation}

TTS-only \textsc{LoRA} fine-tuning of \texttt{collabora/whisper-small-hindi} yields 60.7\% task score, marginally below the Google STT  (Task Score: 66.7\%). We test two interventions to close this gap: PA-noise augmented \textsc{LoRA}, adding spectral shaping and additive noise at SNR=8~dB from real \rk{} clips (Task Score: 60.2\%); and a contrastive learning approach using \textsc{InfoNCE} ~\cite{oord2018representation}, aligning clean and PA-noisy encoder representations of the same utterance (Task Score: 53.6\%). Both task scores fell below vanilla \textsc{LoRA} fine-tuning.

Table~\ref{tab:hindi} shows these interventions affect different metrics without closing the gap: PA-noise augmentation improves platform accuracy (56.7\% vs.\ 46.2\%) but at higher WER (81.9\% vs.\ 65.9\%) and lower train-number accuracy (60.0\% vs.\ 65.0\%), netting a near-identical task score (60.2\% vs.\ 60.7\%); \textsc{InfoNCE} alignment underperforms on all three components (TN: 61.4\%, Plat: 43.8\%, AnnF1: 55.5\%; task score 53.6\%). Neither closes the gap to Google STT (66.7\%), suggesting the synthetic corpus's limitation lies less in acoustic diversity than in the absence of real disfluencies, splice artefacts, and entity distributions that only annotated real PA audio can supply.

\subsection{Error analysis}

Hindi ASR remains substantially more challenging than English, with the best Hindi system achieving a task score of 60.7 compared to 79.7 for English. Analysis of the Hindi ablation models shows that substitution errors dominate (50.5--55.8\% of edit operations), while insertion and deletion rates remain comparatively low (12--14\%), indicating that the models generally preserve utterance boundaries but confuse acoustically similar words. Manual inspection further reveals that these substitutions are concentrated on railway-specific entities, including train names, station names, route mentions, and numerical expressions, whereas the announcement template is recognised consistently. This observation is consistent with the relatively robust announcement type F1 scores (Table~\ref{tab:pertype}) and the gains from DB-aware post-processing (Table~\ref{tab:pp_impact}), which primarily improve entity-centric metrics and task score despite limited reductions in WER.

\section{\rv{} demo and user evaluation}
\label{sec:demo}

\subsection{System interface}

\begin{figure}[t]
    \centering
    \includegraphics[width=0.9\columnwidth]{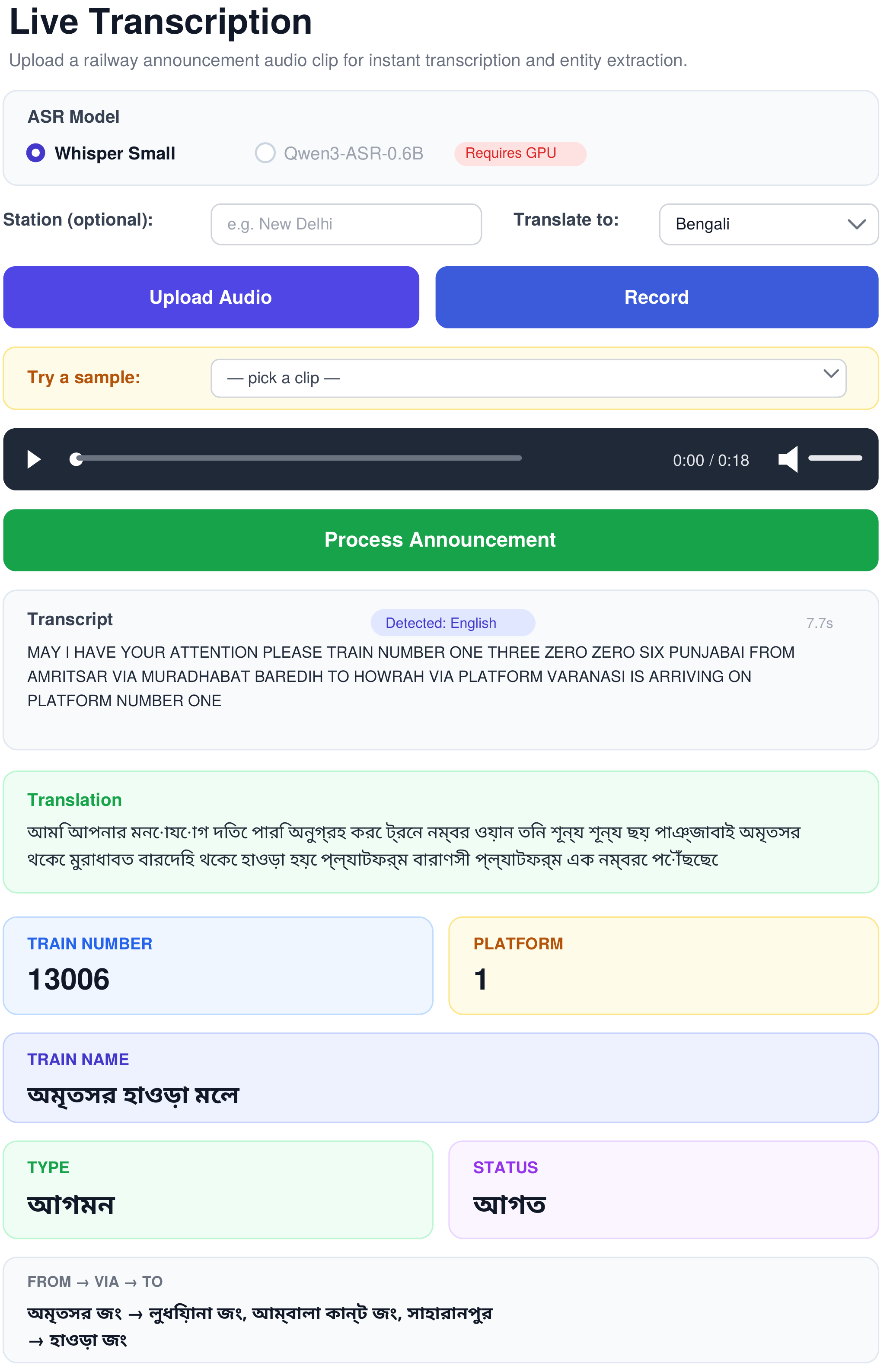}
    \caption{\rv{} demo interface showing English output of PA announcement with Bengali translation.}
    \label{fig:demo}
\end{figure}

The \rv{} interface (Figure~\ref{fig:demo}) is accessible at 
\url{https://huggingface.co/spaces/raianand/RailVani} (demo 
video\footnote{\url{https://youtu.be/Ix99jUYswyk}}), accepting audio upload or live recording, with ten pre-loaded sample clips (five Hindi, five English) for immediate use. For English, users select between two \textsc{LoRA} fine-tuned ASR models --- \texttt{whisper-small-} (default, CPU) or \texttt{qwen3-asr-0.6B} (GPU); Hindi audio is always processed with \textsc{LoRA} fine-tuned \texttt{collabora/whisper-small-hindi}. Users may 
also optionally specify a station to scope entity extraction to local trains. The system returns a full transcript and a structured entity 
card (train number, name, type, status, platform, route), with 
on-demand translation into eight additional Indian languages (these include Bengali, Telugu, Marathi, Tamil, Gujarati, Kannada, Malayalam, and Punjabi) via 
Google Translate for broader accessibility. The whole system is implemented as a Flask app 
on HuggingFace Spaces\footnote{\url{https://huggingface.co/spaces}}.

\subsection{User study}
\label{sec:userstudy}

We conducted a between-subjects study to evaluate whether ASR 
transcripts help passengers extract information from PA announcements. 
Of 169 participants, \textit{N}=99 answered at least one clip (our 
analysis set): \textit{with\_transcript} ($N$=48) or 
\textit{without\_transcript} ($N$=51), of whom 63 completed all 10 clips (5 Hindi, 5 English). For each clip, participants answered three
questions---train number, platform, and announcement type---from which 
we compute a per-clip task score. Respondents spanned native Hindi, 
Bengali, Gujarati, Telugu, and English speakers, all aged 18 or older.
\textit{Task score} shows a consistent positive trend favoring the \textit{with\_transcript} condition for both Hindi (+5.5 points) and English (+4.0 points), though neither reaches statistical significance at this sample size (Table \ref{tab:transcript}).  
Language dominates over transcript condition: mean \textit{task score} is far higher for Hindi clips than English clips (84.5\% vs.\ 63.8\%, Mann--Whitney $U$ test, $p<0.001$). Among the three scored fields, train number has the lowest exact-match accuracy overall (69.9\%), while platform accuracy (75.6\%) and 
announcement type accuracy (79.2\%) are recovered more reliably. A System Usability Scale (SUS)-style questionnaire \cite{brooke1996sus}, completed by 63 of the 99 analysis-set participants, indicates acceptable usability (median score = 90.0). User study responses are available in our dataset\footnote{\url{https://huggingface.co/datasets/raianand/railvaani-study-responses}}, with detailed analysis in Appendix~\ref{app:userstudy}. No PII was collected from participants in this study.



\section{Conclusion}
\label{sec:conclusion}

We presented \rv{}, a bilingual ASR pipeline for Indian railway PA 
announcements, with \rk{} (1,513 clips, 53 stations) and its \textbf{Annotation 
Toolkit}. On English PA, our deployed system (\texttt{whisper-small} + \textsc{LoRA} + PP) 
runs at RTF=0.75; a larger variant (\texttt{qwen3-asr-0.6B} + \textsc{LoRA} + PP) matches 
Google STT (79.7\% vs.\ 79.3\% task score) at RTF=1.37. On Hindi PA, 
\texttt{collabora-whisper-hindi} + \textsc{LoRA} + PP reaches 60.7\% task score 
at RTF=0.83, within 6 points of Google STT (66.7\%). PA-noise and 
contrastive Hindi ablations do not improve over vanilla \textsc{LoRA} + PP, 
indicating real annotated data---not synthetic augmentation---remains the critical bottleneck. A user study (N=63; SUS-style median=90.0) indicates strong perceived usability and reveals a statistically significant Hindi–English comprehension gap among study participants (Task Score: 84.5\% vs. 63.8\%, Mann–Whitney U test, p < 0.001); transcript-condition gains were directionally positive but not statistically significant at this sample size. Future work: more Indian languages, real-data based fine-tuning, faster Hindi ASR, and accessibility features for hearing-impaired passengers.

\paragraph{Limitations.}
\rk{} covers 53 stations; generalisation to all 7,000+ Indian railway stations remains to be validated. In particular, DB-aware entity correction (train number and platform matching via edit-distance against \textit{RailVaani-StationTrainDict}) is only characterised for stations and trains present in this database; for out-of-database entities, the pipeline falls back to uncorrected ASR output. We plan to scale \textit{RailVaani-StationTrainDict} to cover all Indian Railways stations and trains and evaluate correction accuracy at that scale in future work. The 6-point Hindi gap to Google STT likely reflects the scarcity of annotated Hindi PA data rather than a fundamental architectural limitation, consistent with our fine-tuning ablation (\S\ref{sec:ablation}) showing that real acoustic characteristics, rather than synthetic scale, close the adaptation gap. Our SUS respondents ($N$=63) are a subset of the full user study ($N$=99) and may not fully represent its demographic spread; the 55+ age group is smaller than other bands across the study overall ($N$=60 clip responses), warranting caution in generalising age-related findings.

\section*{Ethics and broader impact}

\subsection*{Ethics statement}
\rv{} is motivated by improving railway accessibility for elderly, 
hearing-impaired, and non-native language passengers. Audio clips in 
\rk{} were recorded in public railway stations where PA 
announcements are public broadcasts with no reasonable expectation of 
privacy; no personally identifiable information is present. Annotation 
was conducted voluntarily by research team members with full awareness 
of the study purpose. User study participants provided informed 
consent and responses were anonymised; only demographic group data 
(age range, native language, travel frequency) was collected. \rk{} 
is released under CC-BY-4.0 and the \rv{} system and \textit{Annotation 
Toolkit} under MIT licence, supporting open community extension to 
additional Indian languages and domains.

\subsection*{Broader impact}
\rv{} targets a concrete accessibility gap: PA announcements are 
often unintelligible to hearing-impaired travellers, elderly 
passengers, and non-native speakers, and no low-cost, open-source 
system currently bridges this at Indian Railways' scale (23M+ daily 
passengers). Positive impact includes real-time captioning for 
hearing-impaired users and structured alerts (platform, delay) 
deliverable via mobile or station displays without new hardware, since 
\rv{} runs on CPU. We release \rv{} and \rk{} openly to 
support further work in this direction, and note that responsible 
deployment considerations specific to our results (entity-error 
concentration, the Hindi--English performance gap) are discussed in the limitations section.

\bibliography{custom}

@incollection{gregori2023automatic,
  title={Automatic Speech Recognition (ASR) for Communications with Seniors and Non-Hearing Users at Public Spaces: Speech-To-Text Technology for Live Subtitling and Accessibility},
  author={Gregori, Alessandro and others},
  booktitle={Age-Specific Issues. Language, Spaces, Technologies},
  pages={165--189},
  year={2023},
  publisher={Peter Lang}
}

@inproceedings{sapkota2020accessible,
  title={Accessible Driver Announcement in Public Transportation: A Solution based on Speech-to-Text and Display},
  author={Sapkota, Abhijeet and Shrestha, Raju},
  booktitle={2020 IEEE 8th International Conference on Smart City and Informatization (iSCI)},
  pages={13--19},
  year={2020},
  organization={IEEE}
}

@article{strik1997spoken,
  title={A spoken dialog system for the Dutch public transport information service},
  author={Strik, Helmer and Russel, Albert and Van Den Heuvel, Henk and Cucchiarini, Catia and Boves, Lou},
  journal={International Journal of Speech Technology},
  volume={2},
  number={2},
  pages={121--131},
  year={1997},
  publisher={Springer}
}

@inproceedings{kumar2020railway,
  title={Railway stations announcement system for deaf},
  author={Kumar, Rakesh and Goyal, Vishal and Goyal, Lalit},
  booktitle={Proceedings of the 17th International Conference on Natural Language Processing (ICON): System Demonstrations},
  pages={40--42},
  year={2020}
}

@inproceedings{hsu2017unsupervised,
  title={Unsupervised domain adaptation for robust speech recognition via variational autoencoder-based data augmentation},
  author={Hsu, Wei-Ning and Zhang, Yu and Glass, James},
  booktitle={2017 IEEE automatic speech recognition and understanding workshop (ASRU)},
  pages={16--23},
  year={2017},
  organization={IEEE}
}

@inproceedings{sim2024comparison,
  title={A comparison of parameter-efficient asr domain adaptation methods for universal speech and language models},
  author={Sim, Khe Chai and Huo, Zhouyuan and Munkhdalai, Tsendsuren and Siddhartha, Nikhil and Stooke, Adam and Meng, Zhong and Li, Bo and Sainath, Tara},
  booktitle={ICASSP 2024-2024 IEEE International Conference on Acoustics, Speech and Signal Processing (ICASSP)},
  pages={6900--6904},
  year={2024},
  organization={IEEE}
}

@inproceedings{tang2024improving,
  title={Improving ASR contextual biasing with guided attention},
  author={Tang, Jiyang and Kim, Kwangyoun and Shon, Suwon and Wu, Felix and Sridhar, Prashant},
  booktitle={ICASSP 2024-2024 IEEE International Conference on Acoustics, Speech and Signal Processing (ICASSP)},
  pages={12096--12100},
  year={2024},
  organization={IEEE}
}

@article{hu2022lora,
  title={Lora: Low-rank adaptation of large language models.},
  author={Hu, Edward J and Shen, Yelong and Wallis, Phillip and Allen-Zhu, Zeyuan and Li, Yuanzhi and Wang, Shean and Wang, Lu and Chen, Weizhu and others},
  journal={ICLR},
  volume={1},
  number={2},
  pages={3},
  year={2022}
}

@inproceedings{radford2023robust,
  title={Robust speech recognition via large-scale weak supervision},
  author={Radford, Alec and Kim, Jong Wook and Xu, Tao and Brockman, Greg and McLeavey, Christine and Sutskever, Ilya},
  booktitle={International conference on machine learning},
  pages={28492--28518},
  year={2023},
  organization={PMLR}
}

@article{shi2026qwen3,
  title={Qwen3-ASR Technical Report},
  author={Shi, Xian and Wang, Xiong and Guo, Zhifang and Wang, Yongqi and Zhang, Pei and Zhang, Xinyu and Guo, Zishan and Hao, Hongkun and Xi, Yu and Yang, Baosong and others},
  journal={arXiv preprint arXiv:2601.21337},
  year={2026}
}

@misc{rdso2021ipis,
  title     = {Integrated Passenger Information System ({IPIS})},
  author    = {{Research Designs and Standards Organisation (RDSO)}},
  year      = {2021},
  howpublished = {\url{https://rdso.indianrailways.gov.in/uploads/files/Pamphlet\%20on\%20Integrated\%20Passenger\%20Information\%20System\%20(1).pdf}},
  note      = {Ministry of Railways, Government of India. Accessed: July 2026}
}

@misc{khanuja2021muril,
      title={MuRIL: Multilingual Representations for Indian Languages},
      author={Simran Khanuja and Diksha Bansal and Sarvesh Mehtani and Savya Khosla and Atreyee Dey and Balaji Gopalan and Dilip Kumar Margam and Pooja Aggarwal and Rajiv Teja Nagipogu and Shachi Dave and Shruti Gupta and Subhash Chandra Bose Gali and Vish Subramanian and Partha Talukdar},
      year={2021},
      eprint={2103.10730},
      archivePrefix={arXiv},
      primaryClass={cs.CL}
}

@article{gulati2020conformer,
  title={Conformer: Convolution-augmented transformer for speech recognition},
  author={Gulati, Anmol and Qin, James and Chiu, Chung-Cheng and Parmar, Niki and Zhang, Yu and Yu, Jiahui and Han, Wei and Wang, Shibo and Zhang, Zhengdong and Wu, Yonghui and others},
  journal={arXiv preprint arXiv:2005.08100},
  year={2020}
}

@misc{pulikodan2026vaanicapturinglanguagelandscape,
      title={VAANI: Capturing the language landscape for an inclusive digital India}, 
      author={Sujith Pulikodan and Abhayjeet Singh and Agneedh Basu and Nihar Desai and Pavan Kumar J and Pranav D Bhat and Raghu Dharmaraju and Ritika Gupta and Sathvik Udupa and Saurabh Kumar and Sumit Sharma and Vaibhav Vishwakarma and Visruth Sanka and Dinesh Tewari and Harsh Dhand and Amrita Kamat and Sukhwinder Singh and Shikhar Vashishth and Partha Talukdar and Raj Acharya and Prasanta Kumar Ghosh},
      year={2026},
      eprint={2603.28714},
      archivePrefix={arXiv},
      primaryClass={eess.AS},
      url={https://arxiv.org/abs/2603.28714}, 
}

@article{brooke1996sus,
  title={SUS-A quick and dirty usability scale},
  author={Brooke, John and others},
  journal={Usability evaluation in industry},
  volume={189},
  number={194},
  pages={4--7},
  year={1996},
  publisher={London, England}
}

@article{oord2018representation,
  title={Representation learning with contrastive predictive coding},
  author={Oord, Aaron van den and Li, Yazhe and Vinyals, Oriol},
  journal={arXiv preprint arXiv:1807.03748},
  year={2018}
}

\appendix

\section{RailKosh Annotation Toolkit}

\label{app:toolkit}

\begin{figure*}[h]
    \centering
    \includegraphics[width=\textwidth]{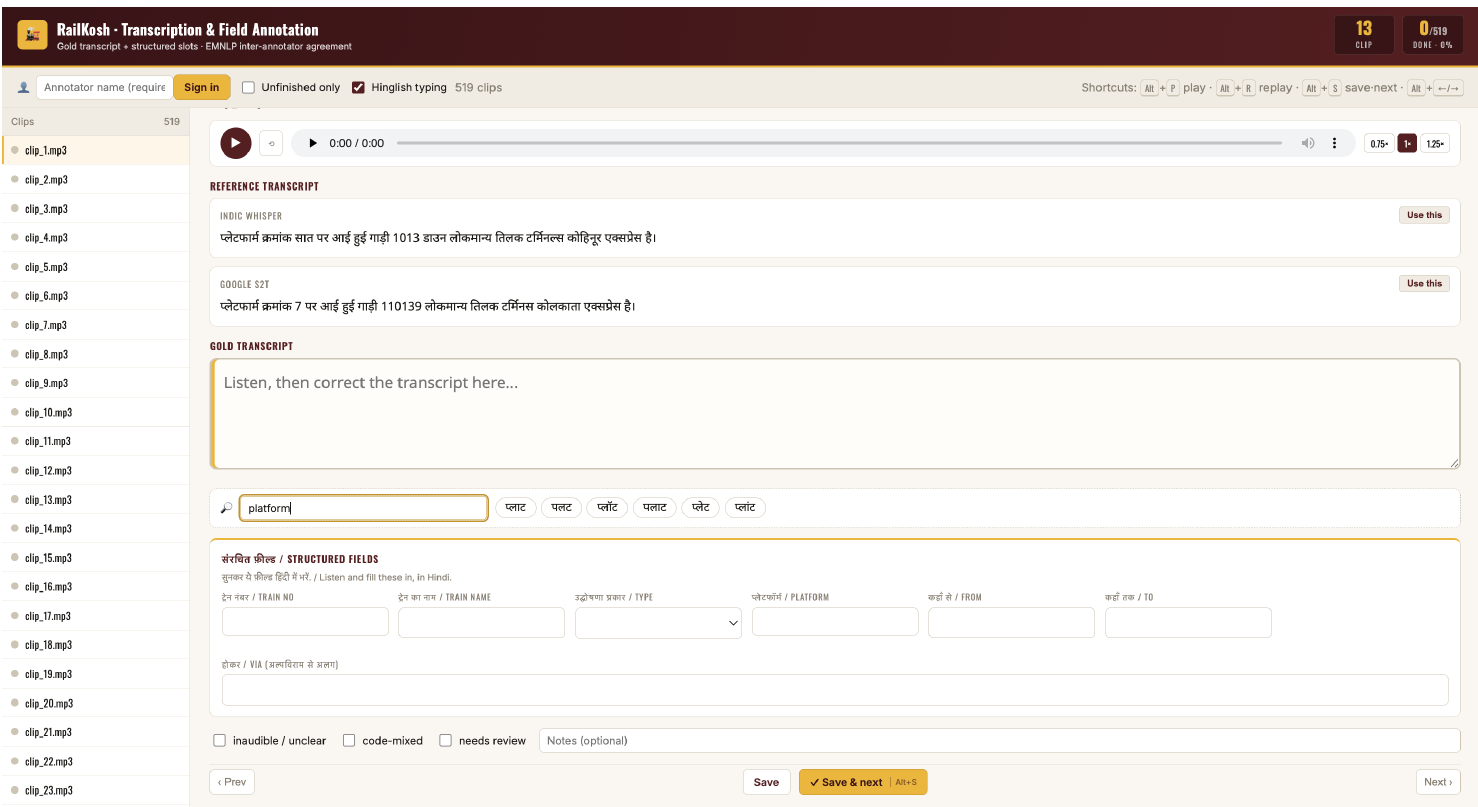}
    \caption{RailKosh Annotation Toolkit interface. The tool 
    displays two silver transcripts (Indic Whisper and Google 
    S2T) as reference, a gold transcript editor with Hinglish 
    typing support, and structured fields (Train No., Train 
    Name, Type, Platform, From) in Hindi. Keyboard shortcuts 
    (Alt+P play, Alt+R replay, Alt+S save-next) accelerate 
    annotation. Progress of each annotator is saved in Google Drive and can be resumed across sessions. Inter-annotator agreement can be calculated at the end.}
    \label{fig:toolkit}
\end{figure*}

The RailKosh Annotation Toolkit (illustrated in Figure \ref{fig:toolkit}) was used to annotate all 1,513 clips in the RailKosh corpus. The interface provides silver transcript reference options like Google S2T with a one-click \textit{Use this} button to pre-fill the gold transcript editor, significantly reducing manual transcription effort. Hinglish typing support converts Roman input to Devanagari in real time 
(e.g., \textit{platform} $\to$ suggested Devanagari variants shown as chips). Structured fields are presented bilingually (Hindi/English labels) for accessibility to annotators with varying Hindi proficiency. Quality flags (\textit{inaudible/unclear}, \textit{code-mixed}, \textit{needs review}) allow annotators to flag problematic 
clips for exclusion or secondary review, ensuring corpus quality. The toolkit is designed to be domain-agnostic and language-agnostic, making it directly reusable for extending \textbf{RailKosh} to additional Indian languages (Marathi, 
Tamil, Telugu, Bengali) and new stations in future work. The toolkit is available at \url{https://github.com/raianand1991/railkosh-toolkit}.

\section{User Study: Detailed Analysis}
\label{app:userstudy}
\begin{table}[h]
\centering
\small
\begin{tabular}{lrrr}
\toprule
\textbf{Native Language} & \textbf{N (EN)} & \textbf{Task (EN)} & \textbf{Task (HI)} \\
\midrule
Hindi    & 189 & 70.0\% & 81.6\% \\
English  & 121 & 66.7\% & 87.8\% \\
Bengali  &  34 & 44.1\% & 88.6\% \\
Gujarati &  20 & 36.7\% & 91.7\% \\
Telugu   &  10 & 93.3\% & 86.7\% \\
\bottomrule
\end{tabular}
\caption{Task Score by participant's native language, split by clip 
language (N = clip responses; groups with $N<10$ clip responses 
omitted). Even native English speakers score substantially higher on 
Hindi clips than English clips, indicating that English clips' lower 
scores reflect acoustic degradation in the audio itself rather than 
language unfamiliarity.}
\label{tab:nativelang}
\end{table}
\begin{table}[h]
\centering
\small
\begin{tabular}{lrrrr}
\toprule
\textbf{Metric} & \textbf{With} & \textbf{Without} & 
\textbf{$\Delta$} & \textbf{$p$} \\
\midrule
Overall Task Score  & 74.2\% & 70.0\% & +4.2 & 0.728 \\
\quad English       & 65.4\% & 61.4\% & +4.0 & 0.507 \\
\quad Hindi         & 84.7\% & 79.2\% & +5.5 & 0.524 \\
\midrule
Train No. accuracy  & 72.9\% & 64.2\% & +8.7 & 0.138 \\
Platform accuracy   & 71.2\% & 71.2\% & +0.0 & 0.719 \\
Type accuracy       & 80.6\% & 76.4\% & +4.1 & 0.492 \\
\bottomrule
\end{tabular}
\caption{With vs without transcript (Mann--Whitney $U$, 
per-participant). All comparisons show a positive but 
non-significant trend favoring \textit{with\_transcript}, except 
platform (no difference); none reach $p<0.05$ at this sample size.}
\label{tab:transcript}
\end{table}
\begin{table}[h]
\centering
\small
\begin{tabular}{lrr}
\toprule
\textbf{Group} & \textbf{N} & \textbf{Task Score} \\
\midrule
\multicolumn{3}{l}{\textit{Travel Frequency}} \\
Rarely ($<$1/year)        & 121 & 72.7\% \\
Occasionally (1--6/year)  & 457 & 74.3\% \\
Regularly ($\geq$monthly) & 194 & 75.5\% \\
\midrule
\multicolumn{3}{l}{\textit{Age Group}} \\
18--24 & 244 & 73.2\% \\
25--34 & 266 & 76.3\% \\
35--44 & 136 & 79.2\% \\
45--54 &  66 & 78.8\% \\
55+    &  60 & 55.0\% \\
\bottomrule
\end{tabular}
\caption{Task Score by travel frequency and age group 
 \textit{(N = clip responses across all participants who provided 
demographic data, not distinct participants; each participant 
contributed up to 10 responses.)}. The travel-frequency effect is now weak; age 
effects remain non-monotonic, with the 55+ group scoring 
lowest.}
\label{tab:demographics}
\end{table}
Four findings stand out. First, cross-referencing task score with 
participants' native language (Table~\ref{tab:nativelang}) shows that 
even native English speakers score markedly higher on Hindi clips than 
English clips (87.8\% vs.\ 66.7\%), and this pattern holds across every 
native-language group with sufficient data --- indicating that 
English clips' lower scores reflect acoustic degradation in a subset 
of the underlying audio rather than a language-comprehension effect, 
consistent with the near-zero SNR reported for RailKosh (Table~1). 
Second, transcripts show a positive trend across 
all metrics (Table~\ref{tab:transcript}). Third, age 
effects are non-monotonic, and the 55+ group scores notably lower 
(55.0\%) than every other age band; the travel-frequency effect seen 
in earlier data has also weakened substantially with the larger 
sample. Fourth, the transcript benefit is concentrated among 
participants hearing clips in their native language (+8.9 points) 
rather than their non-native language ($-$0.4 points); a same-language 
transcript aids comprehension only when the listener can already read 
it fluently, whereas closing a genuine language gap requires 
translation rather than transcription alone. This is precisely why 
\rv{} pairs its transcript output with on-demand translation into 
eight additional Indian languages, rather than offering transcription 
alone.

\end{document}